\documentclass[sigconf,nonacm]{acmart}

\usepackage{booktabs}
\usepackage{array}
\usepackage{multirow}
\usepackage{siunitx}
\usepackage{subcaption}
\usepackage{nicefrac}
\usepackage{algorithm}
\usepackage{algorithmic}
\usepackage{tikz}
\usetikzlibrary{arrows.meta, positioning}
\usepackage{pgfplots}
\pgfplotsset{compat=1.18}
\graphicspath{{img/}}

\setcopyright{none}
\renewcommand\footnotetextcopyrightpermission[1]{}

\title{TRACE: A Three-block Reproducible Assessment Protocol for
LLM-Conditioned Event Generators}
\makeatletter
\g@addto@macro\@titlenotes{{%
  \footnotetext{Code and data are available at \url{https://github.com/alpha-synthesis/trace-arxiv}. The data bundle is also archived at \url{https://doi.org/10.5281/zenodo.23600332}.}}}
\makeatother

\author{Diego Silva Prado}
\affiliation{\institution{Alpha Synthesis Labs}\city{}\country{}}
\email{diego@alphasynthesis.com}

\author{Bruno Caldas de Souza}
\affiliation{\institution{Alpha Synthesis Labs}\city{}\country{}}
\email{caldas@alphasynthesis.com}

\author{Tiago Amaral Penteado de Jesus}
\affiliation{\institution{Alpha Synthesis Labs}\city{}\country{}}
\email{tiago@alphasynthesis.com}

\author{Cristiano Bevitori Maffia De Oliveira}
\affiliation{\institution{Alpha Synthesis Labs}\city{}\country{}}
\email{cbmo@alphasynthesis.com}

\begin{document}

\begin{abstract}
Event-conditioned financial generators simulate stock prices with selected events removed. When a large language model (LLM) extracts event labels from news, those labels can encode the returns they are meant to explain. TRACE is a protocol for evaluating the counterfactual claims of event-conditioned generators. It is applied to ECSDE, a stochastic generator, on 28 current or former Dow Jones stocks over 2018--2023. With realized prices in the extraction prompt, label directions match return signs in 87.5\% of scored two-week windows, against 50.1\% expected under independence. Removing prices and curating the news reduces excess agreement from 37.4 to 1.8 percentage points. Event removal changes paths as specified, verifying only ECSDE's implementation. With the observed event patterns, however, estimators do not reliably recover the signs of planted effects. A synthetic control with recurring event types and constant effects allows a correctly specified least-squares estimator to pass the effect tests. This demonstrates that the effect tests can succeed under favorable conditions.
\end{abstract}



\maketitle
\pdfinfo{/Author (Diego Silva Prado, Bruno Caldas de Souza, Tiago Amaral Penteado de Jesus, Cristiano Bevitori Maffia De Oliveira)}

\section{Introduction}
\label{sec:introduction}

An event-conditioned generator produces stock-price paths that respond to named events, such as a change in interest rates, and can replay a path with an event removed. Such simulations could support stress testing and scenario analysis, applications that motivate synthetic financial data~\cite{assefa_generating_2020, potluruSyntheticDataApplications2024}. Conventional checks ask whether generated returns reproduce market properties such as heavy tails and volatility clustering~\cite{cont_empirical_2001}. These checks do not validate the effects the generator assigns to individual events.

Large language models (LLMs) can supply event labels from news~\cite{nie_survey_2024, cong_textual_2024}. In the Event-Conditioned Stochastic Differential Equation (ECSDE) generator, these labels define factors whose estimated contributions enter a stochastic price model. When realized prices appear in the extraction prompt, the labels can encode the returns they are meant to explain. Their net direction agrees with the return sign in $87.5\%$ of scored two-week windows, against $50.1\%$ expected under independence, while structural and distributional checks pass. The audit finds the same pattern in labels from three LLMs.

\begin{figure*}[t]
\centering
\resizebox{\textwidth}{!}{%
\begin{tikzpicture}[
 every node/.style={font=\small},
 phase/.style={rectangle, rounded corners=4pt, draw=black!70, fill=#1!12,
   minimum height=1.1cm, minimum width=2.6cm, align=center, font=\small\bfseries},
 data/.style={rectangle, draw=black!40, fill=gray!8, minimum height=0.75cm,
   minimum width=2.6cm, align=center, font=\scriptsize},
 block/.style={rectangle, rounded corners=4pt, draw=#1!70!black, fill=#1!10,
   minimum height=1.3cm, text width=2.95cm, align=center, font=\scriptsize,
   execute at begin node={\hyphenpenalty=10000\exhyphenpenalty=10000}},
 note/.style={align=center, font=\scriptsize\itshape, text width=3.15cm, text=black!75},
 tag/.style={font=\scriptsize\bfseries, text=black!65},
 arrow/.style={-{Stealth[length=5pt]}, thick, black!70},
 test/.style={-{Stealth[length=4pt]}, densely dashed, black!50},
]
\node[phase=blue]   (ext) at (0,0)    {P1\\Price-blind\\extraction};
\node[data]         (F)   at (3.45,0)  {$\mathbf{F}\in[0,1]^{T\times K}$\\presence};
\node[phase=orange] (fin) at (6.9,0)  {P2\\Effect estimation\\(TFT, ablation)};
\node[data]         (imp) at (10.35,0) {$b_k$\\daily effect per factor};
\node[phase=green]  (gen) at (13.8,0) {P3\\Generator};
\node[data]         (out) at (17.25,0) {Factual and\\counterfactual paths};
\draw[arrow] (ext) -- (F);
\draw[arrow] (F) -- (fin);
\draw[arrow] (fin) -- (imp);
\draw[arrow] (imp) -- (gen);
\draw[arrow] (gen) -- (out);
\node[data, above=0.35cm of ext] (rag) {Pinned Wikipedia contexts\\(redacted, no prices)};
\node[data, above=0.35cm of fin] (ret) {Daily returns\\(training target)};
\node[data, above=0.35cm of gen] (garch) {GJR-GARCH, jumps,\\drift corrections};
\draw[arrow] (rag) -- (ext);
\draw[arrow] (ret) -- (fin);
\draw[arrow] (garch) -- (gen);
\node[tag, above=0.1cm of F]   {C1};
\node[tag, above=0.1cm of imp] {C2};
\node[tag, below right=0.05cm and -0.35cm of gen] {C3};
\node[block=red]    (b1) at (3.45,-2.6)  {\textbf{B1 Event grounding}\\construction audit, agreement with returns vs.\ independence, next-window placebo};
\node[block=gray]   (sr) at (6.9,-2.6)  {\textbf{Sign-recovery check}\\P2 on planted effects over the real $\mathbf{F}$};
\node[block=violet] (b3) at (10.35,-2.6) {\textbf{B3 Effect validity}\\rolling-origin sign stability, documented effects};
\node[block=gray]   (fg) at (13.8,-2.6) {\textbf{Fidelity guard}\\engine against R0};
\node[block=teal]   (b2) at (17.25,-2.6) {\textbf{B2 Counterfactual consistency}\\matched removal, factual fidelity};
\draw[test] (F) -- (b1);
\draw[test] (fin) -- (sr);
\draw[test] (imp) -- (b3);
\draw[test] (gen) -- (fg);
\draw[test] (out) -- (b2);
\draw[arrow] (sr) -- (b3);
\node[note, below=0.15cm of b1] {pass: no direct price access\\not: informative labels};
\node[note, below=0.15cm of sr] {effect size at which\\$80\%$ of signs are recovered};
\node[note, below=0.15cm of b3] {pass: stable, documented signs\\not: a causal effect};
\node[note, below=0.15cm of fg] {pass: within R0 tolerances\\not: event effects};
\node[note, below=0.15cm of b2] {pass: removal acts as specified\\not: evidence about markets};
\end{tikzpicture}%
}
\Description{Diagram in two rows. The top row shows the ECSDE phases P1 to P3 and the artifacts between them: the presence matrix, the daily effects and the factual and counterfactual paths, marked with the contract conditions C1 to C3. The bottom row shows the TRACE checks under the artifact each one tests, with one line on what a pass shows and what it does not.}
\caption{TRACE applied to ECSDE. The candidate's phases and artifacts (top) and the checks that test them (bottom). R0 denotes the fidelity reference.}
\label{fig:pipeline}
\end{figure*}
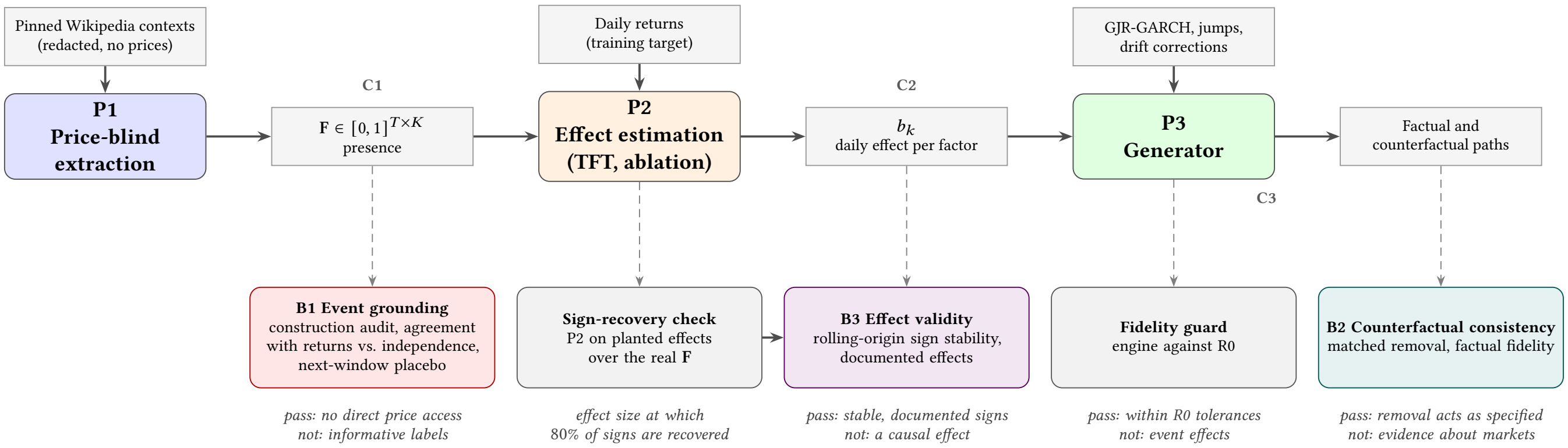

TRACE evaluates the evidence supporting these counterfactual claims (Figure~\ref{fig:pipeline}). It audits how labels were built and whether they echo returns (B1). Matched simulations check event removal using the same calibration and random numbers (B2). Its effect tests ask whether estimated signs hold in later periods and agree with documented responses (B3). A separate experiment measures how reliably estimators recover the signs of known effects. These checks assess empirical support, and they do not identify causal effects from observational market data.

The study covers 28 current or former Dow Jones Industrial Average (DJIA) stocks from 2018 to 2023. R1 uses price-informed labels, whereas R2 uses price-blind labels from curated Wikipedia news contexts. Both runs use the same estimator and generator code. Removing prices and curating the news reduces excess agreement from 37.4 to 1.8 percentage points. The remaining excess is significant under the within-stock test but not under the calendar-window sensitivity analyses, leaving B1 undetermined. Association with returns alone cannot distinguish useful event information from outcome leakage.

Matched removals change the generated paths as specified, but this follows from ECSDE's linear drift and verifies only the implementation. At the small effect sizes considered plausible in this study, limited sign recovery leaves effect tests inconclusive.

A synthetic control with recurring event types and constant, known effects allows a correctly specified least-squares estimator to pass B3, with no passes in panels without effects.

Only $5.8\%$ of R2's news contexts contain an item that names the company. Two-week labels spread a one-day event's effect over about ten trading days, diluting its daily magnitude. In R2, $96\%$ of factor names occur in only one window per stock, leaving too little recurrence for the planned out-of-sample test.

The findings motivate company-specific news, event-level timing and consistently defined event types that can recur across estimation and evaluation periods.

This paper is organized as follows. Section~\ref{sec:related_work} reviews related work. Section~\ref{sec:methodology} presents TRACE and the ECSDE implementation. Section~\ref{sec:experimentalset} presents and discusses the results, positive control and limitations. Section~\ref{sec:conclusion} concludes with directions for generator design and protocol refinement. Appendix~\ref{sec:appendix} provides implementation details and reproducibility information.

\section{Related Work}
\label{sec:related_work}
Statistical fidelity is the central point for synthetic financial series, with the stylized facts of returns defining the minimum requirements~\cite{cont_empirical_2001}. Surveys of synthetic data in finance and beyond identify fidelity, privacy and evaluation as recurring concerns~\cite{assefa_generating_2020, potluruSyntheticDataApplications2024, goyal_systematic_2024}. Generative adversarial networks (GANs), including TimeGAN and Quant~GAN, improve temporal realism and distributional fidelity~\cite{yoon_time-series_nodate, wiese_quant_2020}. Neural stochastic differential equations (SDEs) and neural controlled differential equations (CDEs) provide continuous-time generative and inference formulations~\cite{kidger_neural_2020, kidger_neural_2021}. Diffusion and variational autoencoder (VAE) approaches reproduce several market regularities~\cite{takahashi_generation_2025, acciaio_time-causal_2024}. The cited neural SDE and CDE models do not explicitly incorporate economic drivers, and the diffusion and VAE approaches, like conditional score-based models for general time series~\cite{tashiro_csdi_2021}, represent latent statistical structure without named events.

Several approaches propose to increase the control over simulation. Controllable generators condition paths on trend, volatility or regime rather than on individual events~\cite{xia_market-gan_2024, tanakaCoFinDiffControllableFinancial2025}. Generative market simulators support interactive what-if analysis at the order level, including a trade's market impact~\cite{liMarSFinancialMarket2024}. Interpretable recurrent models can incorporate exogenous variables that are typically predefined~\cite{schwarz_interpretable_2025}. News-based generation adds the task of extracting event inputs from unstructured text.

Extracting events from news predates LLMs, since the event-driven prediction models used structured news events~\cite{ding_deep_2015}. LLM-based simulators such as StockAgent drive investor agents with macroeconomic news, policy changes and global events~\cite{zhangWhenAIMeets2024}, and LLMs have also been used to generate synthetic time series and financial text~\cite{grigoras_synthetic_2024, zuo_reinforcement_2024}. In ECSDE, text-derived factors enter the drift of a classical stochastic engine with Glosten--Jagannathan--Runkle generalized autoregressive conditional heteroskedasticity (GJR-GARCH) volatility and compound Poisson jumps~\cite{glosten_relation_1993, merton_option_1976}. Few of the cited approaches expose an explicit, removable effect for each named event. ECSDE supplies this interface by estimating event-specific effects from data and allowing their contributions to be removed from the simulation.

The relevancy of text-derived inputs for prediction does not settle how their estimated effects should be interpreted. Financial applications of LLMs span forecasting, sentiment analysis and text-conditioned prediction, where textual context can improve market modeling~\cite{li_large_2023, nie_survey_2024, yu_temporal_2023, kurisinkel_text2timeseries_2024}, and retrieving relevant past price and indicator sequences improves LLM stock forecasts~\cite{xiao_retrieval-augmented_2025}. Text-to-factor pipelines extract economically meaningful signals from news and filings, generally without explicit causal directionality~\cite{cong_textual_2024}. Studies suggest that LLMs can also recover documented causal relations and support downstream causal analysis~\cite{kiciman_causal_2023, ban_integrating_2025, zhang_causal_2024, liu_large_2024}, although this can reflect retrieval of causal regularities~\cite{zecevic_causal_2023} and the CLadder benchmark finds difficulties with associational, interventional and counterfactual queries~\cite{jin_cladder_2023}. Causal machine learning estimates counterfactual outcomes over time from recorded treatments~\cite{bica_estimating_2020, melnychuk_causal_2022}. When proposed treatments come from text, evaluating their effects also requires evaluating label construction.

Event extraction can draw on open sources of general news, such as Wikipedia's Current Events Portal, or company-specific corpora such as the Financial News and Stock Price Integration Dataset (FNSPID), which aligns news with stock prices~\cite{dongFNSPIDComprehensiveFinancial2024}. ECSDE uses Wikipedia revisions pinned to each window's end. For either source, extraction must exclude the stock returns being explained. ``Look-ahead'' bias arises when a model knows, or is shown, outcomes unavailable at the historical date being modeled. These outcomes can reach the labels through prices in the prompt, a direct form of target leakage~\cite{kaufman_leakage_2012}, or through pretrained weights that encode historical outcomes~\cite{sarkar_lookahead_2024}. Studies show that LLMs can recall exact economic values from before their knowledge cutoff~\cite{lopezlira_memorization_2025}, and that forecast accuracy rises with a model's propensity to recall the outcome~\cite{gao_lookahead_2025}.

Prompt leakage and model memory require different checks. Tests for model memory anonymize company identifiers~\cite{glasserman_assessing_2023} or evaluate return prediction on headlines published after the cutoff~\cite{lopezlira_chatgpt_2026}. Point-in-time models trained only on earlier text address this route at its source~\cite{drinkall_timemachine_2024, he_chronologically_2025, yan_datedgpt_2026}. TRACE pairs B1's prompt audit with a separate probe of the extraction model's recall of historical returns (Section~\ref{subsec:b1}). Table~\ref{tab:channels} relates these checks to the routes through which outcome information can enter the labels.

\begin{table}[t]
\centering
\caption{Routes by which outcome information can reach LLM labels, and how this study checks each.}
\label{tab:channels}
{\footnotesize
\setlength{\tabcolsep}{3pt}
\begin{tabular}{@{}>{\raggedright\arraybackslash}p{0.17\linewidth}>{\raggedright\arraybackslash}p{0.31\linewidth}>{\raggedright\arraybackslash}p{0.46\linewidth}@{}}
\toprule
Route & Example & Check in this study \\
\midrule
Prompt: prices & Realized prices shown to the LLM & Construction audit\newline B1 agreement statistic \\
\addlinespace
Prompt: news text & News that reports the market move & Redaction\newline LLM and human audits of the contexts \\
\addlinespace
Model memory & Pretrained weights that recall the outcome & Recall probe of the extraction model\newline Not excluded, stated as a limitation \\
\addlinespace
Reverse causality & Events that respond to a price fall in the same window & Not ruled out by B1\newline Stated as a limitation \\
\addlinespace
Non-equity prices & Oil, currency or cryptocurrency moves in the news & Kept by design\newline Counted in the human audit\newline Stated as a limitation \\
\bottomrule
\end{tabular}
}
\end{table}

Evaluation of event effects extends the usual focus on path realism. Synthetic financial generators are assessed with metric suites across different asset universes and implementation-specific calibrations~\cite{assefa_generating_2020, wiese_quant_2020, takahashi_generation_2025, acciaio_time-causal_2024}, emphasizing distributional fidelity or temporal coherence~\cite{yoon_time-series_nodate, kidger_neural_2021}. General benchmarks and sample-level metrics for generative models follow the same logic~\cite{ang_tsgbench_2023, alaa_how_2022}. TRACE complements these metrics with tests of the effects assigned to individual events.

Event studies offer a precedent for assessing market responses by comparing returns around an event with a benchmark for returns without it~\cite{mackinlay_event_1997}. Their sensitivity to planted abnormal returns has long been assessed on real data~\cite{brown_measuring_1980, brown_using_1985}. Causal benchmarking likewise evaluates estimators against known effects using generative models~\cite{neal_realcause_2020, parikh_validating_2022}. TRACE adapts these designs by planting effects in synthetic returns generated from each stock's observed factor-presence matrix. Sign recovery then measures estimator sensitivity and helps interpret tests of the generator's own estimated effects.

Label audits and safeguards against selective analysis have related precedents. B1's label audit follows work on data leakage in machine learning~\cite{kaufman_leakage_2012, kapoor_leakage_2023}. Its next-window placebo follows the logic of negative controls in epidemiology~\cite{lipsitch_negative_2010}. Prespecifying criteria and identifying exploratory analyses follow metascience practice~\cite{nosek_preregistration_2018}, intended to curb unreported tests and p-hacking documented in financial economics~\cite{harvey_presidential_2017}. TRACE uses these precedents to assess label construction and the empirical support for estimated event effects.

\section{Evaluation Protocol and ECSDE Implementation}
\label{sec:methodology}

TRACE evaluates financial generators whose simulated price drift depends on discrete, named events. For a fixed asset panel, it asks whether event labels were constructed without the returns being explained (B1), whether matched event removal changes paths as specified (B2), and whether estimated effects hold in later periods and agree with documented responses (B3). The aim is to replay a path with an event removed or added while holding the remaining simulation settings fixed.

Sign recovery on planted effects measures estimator sensitivity to support interpretation of B3. A separate fidelity guard compares the stochastic engine with the reference configuration R0, defined in Section~\ref{sec:changes}. These checks assess empirical support and do not identify causal effects from observational returns.

\begin{table*}[t]
\centering
\caption{The checks of TRACE: the question each one asks, its statistic and its pass rule.}
\label{tab:protocol}
{\footnotesize
\setlength{\tabcolsep}{4pt}
\begin{tabular}{@{}>{\raggedright\arraybackslash}p{0.12\textwidth}>{\raggedright\arraybackslash}p{0.19\textwidth}>{\raggedright\arraybackslash}p{0.30\textwidth}>{\raggedright\arraybackslash}p{0.33\textwidth}@{}}
\toprule
Check & Question & Statistic & Pass rule \\
\midrule
B1 event grounding & Do the labels encode the outcome they explain? & Construction audit; agreement $A$ of the net label direction with the return sign against the independence baseline $A^{\mathrm{ind}}$ (Eq.~\ref{eq:b1}); next-window placebo; share of market readings & Labels written with access to prices fail\newline Price-blind labels pass when the audit finds no access, the excess is not significant under the within-stock null and the placebo sits at the baseline\newline A significant excess under a clean audit is undetermined \\
\addlinespace
B2 counterfactual consistency & Does removing a factor change the paths as specified? & Realized change $\Delta^{\mathrm{path}}$ against $\Delta^{\mathrm{exp}}$ (Eq.~\ref{eq:b2}) over matched paths, for single factors and for groups; factual fidelity against R1 & Per factor: correct sign, $\Delta^{\mathrm{path}}/\Delta^{\mathrm{exp}}\in[0.5,2]$ and a change above two seed-to-seed standard deviations (s.d.), on $\geq90\%$ of a stock's eligible factors, on $\geq24/28$ stocks\newline Positive-effect group: correlation of expected and realized changes across stocks $\geq0.8$\newline Factual fidelity: Kolmogorov--Smirnov (KS) distance within $0.02$ of R1's and terminal tracking error at most $0.05$ log units worse, on $\geq24/28$ stocks \\
\addlinespace
B3 rolling origin & Does an estimated sign hold in a later year? & Agreement of the learned sign with the next year's in-window excess return, true labels against labels moved to permuted windows, at origins 2021--2023 & One-sided Wilcoxon $p<0.01$ pooled over stocks and a positive median difference at $\geq2$ of 3 origins\newline A factor needs $\geq5$ active days before the origin and in the test year, a stock $\geq5$ such factors and $\geq2$ origins \\
\addlinespace
B3 documented effects & Do the signs agree with documented responses? & Share of classified stock-factor rows whose estimated sign matches the documented sign & Pooled agreement $\geq0.60$, calendar-cluster bootstrap $p<0.01$ and no class with $n\geq20$ below $0.50$\newline Classes with $n<15$ are not tested \\
\addlinespace
Sign-recovery check & From which effect size is a B3 failure informative? & Share of planted signs recovered on the candidate's own presence, for up to 10 factors per stock active on $\geq20$ days, at $\beta\in\{0.05,0.1,0.2,0.3\}$ s.d.\ per active day & A B3 failure reads as ``no effect detectable'' only where $\geq80\%$ of planted signs are recovered \\
\addlinespace
Fidelity guard & Is fidelity within tolerance of R0? & $s_\sigma$, $D_{\mathrm{KS}}$ and $\bar\rho_{|\hat r|}$ (Eq.~\ref{eq:guard}) over 30 paths against R0 & $s_\sigma$ within $0.05$ of R0's, $D_{\mathrm{KS}}$ at most $0.02$ above it and $\bar\rho_{|\hat r|}$ at least $70\%$ of it, on $\geq26/28$ stocks \\
\bottomrule
\end{tabular}
\par\vspace{2pt}{\raggedright
Analysis choices affecting interpretation are summarized in Appendix~\ref{app:analysis-record}. R0 paths are generated with the same codebase as R1 and R2 (Section~\ref{sec:changes}); the reference comparison is detailed in Appendix~\ref{app:defects}.\par}
}
\end{table*}

\subsection{Generator Requirements}
\label{subsec:protocol-overview}

\label{def:contract}
A candidate generator $\mathcal{G}$ must expose an explicit presence matrix $\mathbf{F}\in[0,1]^{T\times K}$, a documented label-construction procedure and a direction for each label (C1). It must also expose an interpretable drift with per-factor effects $b_k$ whose contributions can be read and removed (C2). Its calibrated stochastic engine must replay the same random numbers and calibration with chosen factors switched off (C3). Figure~\ref{fig:pipeline} connects these requirements to ECSDE's artifacts and the checks applied to them.

Generators without a factor interface, such as TimeGAN~\cite{yoon_time-series_nodate} or a Neural SDE with free drift~\cite{kidger_neural_2021}, can be compared on distributional fidelity but cannot be tested for named-event removal through TRACE.

\subsection{Protocol Blocks}
\label{sec:protocol}

The blocks examine the evidence linking event labels to simulated returns. Their statistics and decision rules are specified in Table~\ref{tab:protocol}.
\subsubsection{B1: Event grounding}
Labels must be constructed without access to the returns they are intended to explain. The construction audit checks that extraction excludes prices and text reporting them, using LLM review agents and a random sample inspected by a human auditor blind to returns (Appendix~\ref{app:corpus}). The association check compares the signs of each window's realized return $r_w$ and its magnitude-weighted net label direction $s_w=\sum_k d_{wk}m_{wk}$, where $d_{wk}$ and $m_{wk}$ are the direction and magnitude of factor $k$ in window $w$ (Section~\ref{sec:pipeline_overview}). Catch-all noise factors are excluded from $s_w$, and windows with $s_w=0$ or $r_w=0$ are not scored. The agreement $A$ and its independence baseline $A^{\mathrm{ind}}$ are computed as follows:
\begin{equation}
\begin{aligned}
A&=\Pr\bigl[\operatorname{sign}s_w=\operatorname{sign}r_w\bigr],\\
A^{\mathrm{ind}}&=\Pr[r_w>0]\,\Pr[s_w>0]+\Pr[r_w<0]\,\Pr[s_w<0],
\end{aligned}
\label{eq:b1}
\end{equation}
where each $\Pr$ is a share of the scored windows. The baseline $A^{\mathrm{ind}}$ is the agreement expected if the two signs were independent, as in the direction-of-change test of Pesaran and Timmermann~\cite{pesaran_simple_1992}. B1 reports the excess $A-A^{\mathrm{ind}}$. It also counts factor occurrences that are market readings (volatility indices, yields, index or price moves) and pairs window $w$'s direction with window $w{+}1$'s return as a placebo. Association alone cannot distinguish leakage from useful information. The descriptive reference levels are $A\leq0.70$ (most price-informed agreement removed) and $A\geq0.80$ (agreement survives without prices, from an unidentified source), with the placebo expected at the baseline and market-reading names near zero. These interpretations assign no verdict.

The null used for the verdict permutes returns within each stock. Shared event dates can make tests assuming independent observations over-reject even when cross-sectional correlation is low~\cite{kolari_event_2010}. Two calendar-window sensitivity analyses therefore resample whole calendar windows jointly across stocks, preserving this dependence as in clustering by time~\cite{petersen_estimating_2009}. A bootstrap supplies the reported confidence intervals (CIs) for the excess, and a permutation moves whole calendar windows. The reported verdict uses the within-stock null and the decision rule (Table~\ref{tab:protocol}).

A B1 pass supports the audited exclusion of direct price access. Other routes of outcome information remain possible (Table~\ref{tab:channels}).

\subsubsection{B2: Counterfactual consistency}
Each counterfactual replays the factual paths' random numbers, background variance and drift corrections ($\mu_t$ in Eq.~\ref{eq:causal_sde}), with chosen factors switched off. For a removal set $R$, the expected change in mean daily log-return is a weighted sum of the removed effects:
\begin{equation}
\Delta^{\mathrm{exp}}_R=-\sum_{k\in R}p_k\,b_k ,
\label{eq:b2}
\end{equation}
with $p_k$ the share of days on which factor $k$ is present and $b_k$ its estimated daily effect (Section~\ref{sec:pipeline_overview}). The realized change $\Delta^{\mathrm{path}}_R$ averages the counterfactual-minus-factual mean daily close log-return over 10 matched paths and five simulation seeds (ten for group removals). Eligible factors are non-baseline (not catch-all noise, and active on at most $80\%$ of days) and active on at least 20 days. Single factors are judged individually. Groups contain all eligible factors with $b_k>0$ or all with $b_k<0$. Both are reported, and the positive group is judged across stocks.

Factual fidelity compares the factual paths with R1, whose labels had access to realized prices, on KS distance to real returns and terminal tracking error. The comparison measures relative tracking against the tolerances in Table~\ref{tab:protocol}. With drift linear in the activations, the per-factor criteria hold by construction, so B2 verifies the implementation.

\subsubsection{B3: Effect validity}
B3 assesses whether the estimated signs of $b_k$ hold in later periods and agree with documented effects, using the non-baseline factors defined for B2.

The rolling-origin test estimates $b_k$ before each origin in 2021--2023 and compares its sign with the factor's realized in-window excess return in the following year. Agreement is compared with a run whose labels are moved to permuted windows, pooled over stocks with enough eligible factors (Table~\ref{tab:protocol}).

The documented-effects test classifies factor names, without descriptions, by word-boundary rules into event classes with documented signs. These cover US monetary tightening ($-$) and easing ($+$) for non-financial stocks~\cite{bernanke_what_2005}, oil-price increases ($+$) for energy stocks~\cite{sadorsky_risk_2001}, and own-company earnings beats ($+$) and misses ($-$)~\cite{ball_empirical_1968}. The list is audited by a reviewer blind to the learned signs and fixed before any test sign is computed. Bernanke and Kuttner~\cite{bernanke_what_2005} estimate a negative response to surprise tightening for a broad index and all ten Fama--French industry portfolios, insignificant for energy and utilities (the panel's CVX and XOM stay in the class). Sadorsky~\cite{sadorsky_risk_2001} documents the oil response for Canadian oil and gas stocks. The documented signs refer to policy and earnings ``surprises'', whereas factor names record events, so agreement is expected to be imperfect even for real effects.

\subsubsection{Sign-recovery check}
The sign-recovery experiment measures estimator sensitivity on synthetic panels built from the candidate's own presence matrices, following the planted-abnormal-return design used in event studies~\cite{brown_measuring_1980, brown_using_1985}. For each stock, up to $10$ eligible factors (non-baseline, active on at least 20 days) receive effects $\pm\beta\sigma$, where $\sigma$ is the stock's return standard deviation and $\beta\in\{0.05,0.1,0.2,0.3\}$. These effects are added to GJR-GARCH returns with Student-$t$ errors fitted to that stock.

A B3 failure is read as ``no effect detectable'' only where the estimator recovers at least $80\%$ of planted signs. Otherwise it is inconclusive at that effect size. For a constant planted effect $\theta_k=\pm\beta\sigma$ observed over $n_k$ active days under Gaussian noise of known scale $\sigma$, the mean return $\bar r_k$ over those days recovers the sign of $\theta_k$ with the following probability:
\begin{equation}
\Pr\bigl[\operatorname{sign}\bar r_k=\operatorname{sign}\theta_k\bigr]\approx\Phi\bigl(\beta\sqrt{n_k}\bigr),
\label{eq:ideal}
\end{equation}
where $\Phi$ is the standard normal cumulative distribution function. This probability is the best achievable from a factor's own data under that noise model.

\subsubsection{Fidelity guard}
The fidelity guard compares distributional fidelity with R0 using 30 synthetic paths per stock. With $r_t$ the real and $\hat r_t$ a synthetic daily close log-return, the guard uses three metrics:
\begin{equation}
\begin{aligned}
&s_\sigma=\sigma_{\hat r}/\sigma_r,\qquad D_{\mathrm{KS}}=\sup_x\bigl|G_r(x)-G_{\hat r}(x)\bigr|,\\
&\bar\rho_{|\hat r|}=\tfrac{1}{10}\textstyle\sum_{\ell=1}^{10}\operatorname{corr}\bigl(|\hat r_t|,|\hat r_{t-\ell}|\bigr).
\end{aligned}
\label{eq:guard}
\end{equation}
The scale ratio $s_\sigma$ divides the standard deviation $\sigma_{\hat r}$ of synthetic returns by that of real returns, $\sigma_r$. The KS distance $D_{\mathrm{KS}}$ is the largest gap between the empirical distribution functions $G_r$ and $G_{\hat r}$ of real and synthetic returns over return values $x$. The clustering statistic $\bar\rho_{|\hat r|}$ averages the lag-$\ell$ sample autocorrelation $\operatorname{corr}(|\hat r_t|,|\hat r_{t-\ell}|)$ of absolute synthetic returns over $\ell=1,\dots,10$. Each metric is computed per path and averaged over the 30 paths. In real returns, volatility clustering appears as a positive autocorrelation of absolute returns that persists over several days~\cite{cont_empirical_2001}.

\subsection{ECSDE Implementation}
\label{sec:pipeline_overview}

ECSDE implements the required interface in three phases (Figure~\ref{fig:pipeline}). P1 extracts labels from news, P2 estimates one daily effect per factor, and P3 adds active-factor effects to a calibrated stochastic engine that can replay paths with factors removed.
\subsubsection{P1: price-blind extraction}
For each stock and two-week window (155 over 2018--2023), an LLM reads a news context and returns named factors with direction $d\in[-1,1]$ and magnitude $m\in[0,1]$. Five answers are sampled per window. Factors appearing in at least three answers are retained, their directions and magnitudes averaged, and the window's magnitudes renormalized to sum to one. The daily presence matrix $\mathbf{F}$ records the magnitude of each factor whose window covers that day. The prompt contains no price, return or volume.

Each context contains 50 de-duplicated Wikipedia Current Events items, with day pages pinned to revisions at or before the window's end. The retrieval query names the company, and items naming it are ranked first. Items mentioning stock markets, equities or market outcomes are removed whole and replaced, hiding the number of removals (Appendix~\ref{app:corpus}). Link-only headers, Federal Reserve Economic Data (FRED) market series (VIX, Treasury yields) and Securities and Exchange Commission (SEC) filing stubs are excluded. Contexts are precomputed and fixed before any extraction call.

\subsubsection{P2: effect estimation}
P2 predicts daily returns from ten-day windows of $\mathbf{F}$ with a Temporal Fusion Transformer (TFT)~\cite{lim_temporal_2020}, pairing presence on day $t$ with the return from $t$ to $t{+}1$. Its effect estimate $b_k$ is the mean change in close-return prediction when factor $k$ is zeroed, pooled over all training windows and days on which $k$ is active, in daily log-return units. The primary data-sign variant learns signs from returns. The secondary LLM-sign variant pulls signs toward label directions through a training hinge penalty, then reverses conflicting effects and scales their magnitudes by the label's $|d|$. Sign-based tests use the majority sign over five training seeds.

\subsubsection{P3: generation}
The generator evolves the synthetic close log-return $\hat r_t$ of day $t$ as follows:
\begin{equation}
    \hat r_t = \mu_t + \sum_{k=1}^{K} a_{tk}\, b_k + \sigma_t\,\varepsilon_t + J_t ,
    \label{eq:causal_sde}
\end{equation}
where $K$ is the stock's number of factors, $\mu_t$ is the drift correction described below and $a_{tk}\in\{0,1\}$ is factor $k$'s activation on day $t$, drawn from its presence indicator after 21-day smoothing and a random shift of up to $\pm10$ days. Volatility $\sigma_t$ follows a GJR-GARCH(1,1)~\cite{glosten_relation_1993} fitted per stock, and $\varepsilon_t$ are skewed Student-$t$ draws~\cite{fernandez_bayesian_1998} standardized across the paths simulated together at each date (implementation issues in Appendix~\ref{app:defects}). The compound Poisson jump $J_t$~\cite{merton_option_1976} has higher intensity in turbulent segments.

The drift corrections $\mu_t$ pin factual paths to history, and daily returns are clipped at $\pm0.20$ (Appendix~\ref{app:engine}). Removing the factor term from Eq.~\ref{eq:causal_sde} gives the engine without effects. Matched counterfactuals replay the factual paths' drift corrections, background variance and random numbers with chosen factors switched off. Auxiliary microstructure models derive the open, high, low and volume channels from the close.

\subsection{Stocks and Data}
\label{sec:universe}

The panel contains 28 large US stocks, all current or former Dow Jones Industrial Average constituents (Table~\ref{tab:universe}). It was fixed in 2026 and represents no single historical index membership (XOM left in 2020 and AMZN joined in 2024), introducing hindsight selection. Daily dividend-adjusted prices cover January 2018 to December 2023 ($T=1{,}509$ trading days), spanning the February 2018 volatility shock, US--China trade frictions, the COVID-19 crash and the 2022 tightening cycle. Extraction uses GPT-4o-mini through OpenRouter at temperature $0.05$, with five calls per window ($21{,}703$ calls sent in the primary arm).

\subsection{Experimental Configurations}
\label{sec:changes}

Three label sets are compared on the same stock-windows, varying price access and news preparation (Table~\ref{tab:labelsets}). The price-informed labels (A0) are extracted with realized prices in the prompt, while A1 and R2 use price-blind extraction with different news contexts. R1 uses A0, and R2 is the primary arm. A1 is evaluated only in B1.

R1 and R2 share the estimator and generator specified above. The fidelity guard uses R0, a reference configuration with the alternative estimation and generation settings detailed in Appendix~\ref{app:defects}. All three configurations run in the same codebase. R0 serves the fidelity guard, and R1 serves B2's factual-fidelity comparison.

\begin{table}[t]
\centering
\caption{Label sets compared by B1 and the arms that use them.}
\label{tab:labelsets}
{\footnotesize
\setlength{\tabcolsep}{3pt}
\begin{tabular}{@{}>{\raggedright\arraybackslash}p{0.12\linewidth}>{\raggedright\arraybackslash}p{0.28\linewidth}>{\raggedright\arraybackslash}p{0.31\linewidth}>{\raggedright\arraybackslash}p{0.17\linewidth}@{}}
\toprule
Label set & Prompt & News & Arm \\
\midrule
A0 & Window's prices shown$^{*}$ & Uncurated corpus (duplicates, market series) & R1 (reference) \\
\addlinespace
A1 & No prices & Uncurated corpus, market-move sentences removed & --- \\
\addlinespace
R2 labels & No prices & Curated, pinned and redacted contexts & R2 (primary) \\
\bottomrule
\end{tabular}
\par\vspace{2pt}
$^{*}$Five stocks (AAPL, DIS, JPM, MSFT, XOM) were labeled from prices alone, with the generator's fallback prompt for windows without news.
}
\end{table}

\section{Results and Discussion}
\label{sec:experimentalset}

R1 and R2 use the same estimator and generator. R1 uses price-informed labels (A0), while R2, the primary configuration, uses price-blind labels from curated news (Table~\ref{tab:labelsets}). Results below use signs learned from returns. Variants constrained by LLM directions are reported in Appendix~\ref{app:extra}, and seeds and hyperparameters in Appendix~\ref{sec:app-reproducibility}.

\subsection{Implementation Checks and Fidelity Guard}
\label{subsec:gates}

Both configurations pass the fidelity guard on $28/28$ stocks against R0, using the same seed and 30 paths per stock (Section~\ref{sec:changes}). The guard also passes with $b=0$, $-b$ and shuffled $b$, showing its insensitivity to the event effects. Matched single-factor removals change the daily return by exactly $-b_k$ on at least $99.6\%$ of active days in every stock (minimum shares $0.998$ in R1 and $0.996$ in R2). Departures occur where the $\pm20\%$ return clip binds.

\subsection{B1: Event Grounding}
\label{subsec:b1}

\begin{figure}[t]
\centering
\includegraphics[width=\columnwidth]{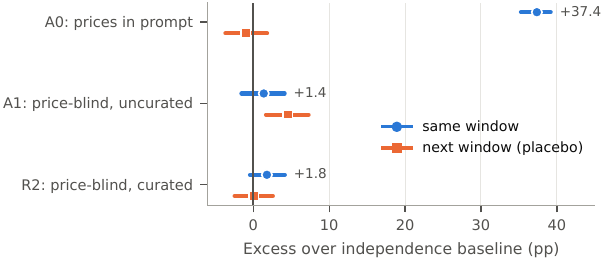}
\Description{Dot plot of the excess agreement over the independence baseline for the label sets A0, A1 and R2, in the same window and in the next window, with confidence intervals. Only A0 shows a large same-window excess, about 37 points. A1 shows a small next-window excess, and the R2 intervals cover zero.}
\caption{B1, event grounding: excess agreement over the independence baseline, by label set.}
\label{fig:b1}
\end{figure}

With prices in the prompt, A0's net label direction matches the same window's return in $87.5\%$ of scored windows, against $50.1\%$ expected under independence (Table~\ref{tab:b1}). A0 therefore fails the event-grounding requirement. For A1, extracted without prices from the uncurated corpus, the calendar-window interval for the same-window excess includes zero, but $70\%$ of factor occurrences remain market readings and the labels align with the following window. With curated news (R2), agreement is $48.2\%$ against $46.4\%$ expected, an excess of $+1.8$ points ($95\%$ CI $[-0.4, +4.2]$), with market readings at $1.5\%$ and the next-window placebo at the baseline (Figure~\ref{fig:b1}).

R2 passes the construction audit. A human auditor, blind to returns, found no stock-market move or event after the window in 759 news items from 100 randomly drawn contexts. Every item in those contexts mentioning a market, index, price or percentage term was inspected. The one-sided $95\%$ upper bounds are $3\%$ of contexts for items with such terms and $1\%$ of the other items (Appendix~\ref{app:corpus}).

B1 nevertheless remains undetermined for R2. The within-stock test used for the verdict detects the small excess ($p=0.002$). The calendar-window sensitivity analyses give one-sided $p=0.052$ for the bootstrap (two-sided $0.10$) and $p=0.064$ for the permutation. Using a per-stock independence baseline leaves the excess unchanged ($+1.8$ points, $95\%$ CI $[-0.5, +4.0]$).

The A0 excess is detectable under small amounts of label contamination and also appears in price-informed labels from Claude Haiku 4.5 and Gemini 2.5 Flash. Contamination, lag and cross-model results are detailed in Appendix~\ref{app:b1}.

R2 labels show little directional alignment with returns. Agreement beyond chance is low (Cohen's $\kappa=0.03$), and the labels are predominantly bearish ($22\%$ of labeled windows bullish, against $56\%$ of windows with positive returns). Only $5.8\%$ of contexts name the company. Low alignment also holds against market and stock-specific returns (Appendix~\ref{app:b1}).

The extraction model can recall some outcomes. Asked only whether a stock rose or fell within each window, without news or prices, GPT-4o-mini agrees with the realized sign $3.4$ points beyond a per-stock independence baseline ($95\%$ CI $[1.1, 5.5]$), with no excess in the next window. R2's label directions show no detectable alignment with these answers ($+0.3$ points, CI $[-2.0, 2.6]$).

\begin{table}[t]
\centering
\caption{B1, event grounding: agreement of the labels' net direction with the realized return, by label set.}
\label{tab:b1}
\resizebox{\linewidth}{!}{%
\setlength{\tabcolsep}{3pt}
\begin{tabular}{@{}lrrrrr@{}}
\toprule
Labels & Agree & Indep. & Excess [95\% CI] & Placebo & Market \\
\midrule
A0 (R1's labels): prices in prompt & 0.875 & 0.501 & $+0.374$ [0.353, 0.392] & $-0.010$ & 58\% \\
A1: price-blind, uncurated corpus & 0.496 & 0.482 & $+0.014$ [$-$0.016, 0.041] & $+0.046^{*}$ & 70\% \\
R2: price-blind, curated & 0.482 & 0.464 & $+0.018$ [$-$0.004, 0.042] & $+0.001$ & 1.5\% \\
\bottomrule
\end{tabular}%
}
\par\vspace{2pt}{\footnotesize $^{*}$95\% CI $[0.017, 0.073]$: the A1 labels align with the following window.\par}
\end{table}

\subsection{B2: Counterfactual Consistency}
\label{subsec:b2}

Both configurations meet the per-factor requirements on all 28 stocks, with realized-to-expected ratios of $0.88$--$1.07$ and group correlations of at least $0.9999$ (Table~\ref{tab:b2}). The group statistic compares $\sum_k p_kb_k$ with itself, while ``visible'' refers only to seed-to-seed variation in the activation schedule. These checks verify the removal mechanism.

R2 fails the factual-fidelity criterion against R1. Its KS distance differs by at most $0.004$, but its terminal tracking error exceeds R1's by more than $0.05$ log units on five stocks ($23/28$ pass, $24$ required). R1 is the price-informed tracking reference and is not evaluated on this criterion. Per-stock errors, matched paths and exploratory comparisons are given in Appendix~\ref{app:b2} (Figures~\ref{fig:tracking} and~\ref{fig:counterfactual}).

B2 covers only $2.4\%$ of R2's non-baseline factors, a median of 9 per stock, because it requires at least 20 active days. Within that minority, the per-factor checks still pass when presence is shifted circularly by three years. Removing, reversing or shuffling effects barely changes distributional fit, which is driven by calibration (Appendix~\ref{app:b2}).

Individual removals are small relative to path noise. In R2 the median single-factor effect is $0.07\%$ per year, $91\%$ of eligible factors are below $1\%$ per year, and the median cumulative removal is $0.03$ of the standard deviation of factual cumulative returns ($0.18$ in R1). Smoothing and random shifts place about $40\%$ of the effect on event days and $30\%$ in the 20 trading days before an active period begins. These removals act on regimes spanning about $\pm 20$ trading days.

\begin{table}[t]
\centering
\caption{B2, counterfactual consistency (data-sign variants).}
\label{tab:b2}
{\small
\setlength{\tabcolsep}{4pt}
\begin{tabular}{@{}lrr@{}}
\toprule
 & R1 & R2 \\
\midrule
Sign / ratio / visible (per factor) & 28 / 28 / 28 & 28 / 28 / 28 \\
Corr.\ expected vs.\ realized (groups) & 1.00000 & 0.99991 \\
Factual fidelity vs.\ R1 & --- & \textbf{23}/28 \\
Median single-factor effect (\%/yr) & 0.48 & 0.067 \\
Factors under 1\%/yr & 67\% & 91\% \\
\midrule
Verdict & PASS & FAIL \\
\bottomrule
\end{tabular}
}
\end{table}

\subsection{Sign-Recovery Check}
\label{subsec:power}

\begin{figure}[t]
\centering
\includegraphics[width=\columnwidth]{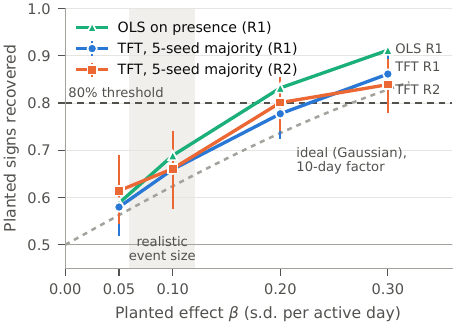}
\Description{Line chart of the share of planted signs recovered against the planted effect size, for the five-seed TFT on R1 and R2 presence and for least squares on R1 presence, with a dashed 80 percent line, a shaded band of realistic effect sizes and a dotted ideal reference.}
\caption{Sign-recovery check: share of planted signs recovered, by planted effect size.}
\label{fig:power}
\end{figure}

On returns with known effects planted on the observed presence matrices, no tested estimator reaches $80\%$ sign recovery at $\beta\leq0.1$ s.d.\ per active day. The primary five-seed TFT reaches the threshold only at $\beta=0.3$ on R1 presence and $\beta\geq0.2$ on R2 (Figure~\ref{fig:power}). The latter is borderline, with recovery of 0.80 and a lower confidence bound of 0.74 at 0.2. OLS reaches the threshold at $\beta\geq0.2$ on both presence matrices (Table~\ref{tab:power}, Appendix~\ref{app:power}). Intervals use a $95\%$ stock-cluster bootstrap.

Plausible event effects lie below these thresholds. A one-day move of $1\%$, about the stock-index response to a 25-basis-point policy-rate surprise~\cite{bernanke_what_2005}, becomes about $0.06$ s.d.\ per active day when spread over a ten-day window ($0.03$--$0.08$ across stocks). After removing sampling noise, R1's recurring factors imply an effect spread of about $0.12$ s.d.\ per active day, likely overstated by their price-informed labels. No such spread is detectable in R2. These values define the shaded range in Figure~\ref{fig:power}. At these magnitudes, a failed effect test is inconclusive under the sign-recovery rule (Table~\ref{tab:protocol}).

The check covers factors active on at least 20 days, with medians of 39 in R1 and 20 in R2. In R2 they account for $5.5\%$ of factor-days. Most R2 factors occur in one window of about 10 days and are excluded. The ideal Gaussian reference (Eq.~\ref{eq:ideal}) and additional estimator diagnostics are detailed in Appendix~\ref{app:power}.

\subsection{B3: Effect Validity}
\label{subsec:b3}

Effect validation is limited by sparse recurrence and overlapping factor presence. In R2, $90\%$ of non-baseline factors share their exact presence pattern with another factor, so their individual $b_k$ are not separately identified. The factor channel largely fits a drift for each window, with little evidence that its individual effects can be reused on new occurrences.

\subsubsection{Rolling origin}
The test could not be run on R2. The extractor names factors freely in each window, and $96\%$ of R2's stock-factor names (R1, $86\%$) occur in a single window (Figure~\ref{fig:recurrence}, Appendix~\ref{app:b3}). Only 1 of 84 stock-origins has the five factors active in both training and test years that the test requires. Spelling normalization does not resolve the lack of recurrence, and topic-based merging would combine events of opposite sign. On R1, the primary TFT fails (one-sided Wilcoxon $p=0.068$), and its recurring factors are mostly market readings and price-informed descriptions.

\subsubsection{Documented effects (R2)}
The audited list contains 46 tightening and 24 easing stock-factor rows, drawn from only five calendar windows. Three windows hold 68 of the 70 rows. The oil-price class has 12 rows, below the $n=15$ minimum, and no factor name matches the earnings classes. With five event windows, a one-sided sign test cannot reach $p<0.01$ (its minimum is $1/32\approx0.03$), and cluster-bootstrap inference is unreliable.

The primary TFT matches the documented direction on $0.54$ of rows (nominal cluster-bootstrap $p=0.37$), below the $0.60$ criterion. Easing agreement is $0.25$, below the $0.50$ floor, while tightening agreement of $0.70$ rests on only three clusters. OLS also fails ($0.44$, $p=0.59$). The March 2020 rate cut coincided with the crash, so its realized return has the opposite sign to the documented response. A return-tracking estimator fails in the same way, leaving this test unable to distinguish an event effect from return tracking (Appendix~\ref{app:b3}).

\subsection{Positive Control}
\label{subsec:pc}

A positive control tests B3 with recurring event types and known effects, using synthetic panels called worlds. Each world keeps the calendar and two-week windows of the 28 stocks, with correlated GJR-GARCH noise and 12 recurring event types, seven tied to real calendars and five synthetic. On active days, each type shifts returns by $\beta$ standard deviations. Labels are built without returns. The unchanged B1 and B3 scripts score 1,000 worlds without effects and 200 per non-zero $\beta$ with OLS, correctly specified for this design. Seven worlds are also scored with the five-seed TFT and B2, three each at $\beta=0$ and $0.25$ and one at $0.12$ (Appendix~\ref{app:pc}).

\begin{figure}[t]
\centering
\includegraphics[width=\columnwidth]{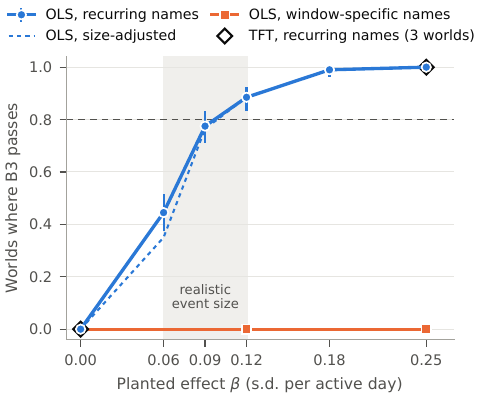}
\Description{Line chart of the share of synthetic worlds in which B3 passes against the planted effect size. Least squares with recurring names rises from zero without effects to nearly one at 0.18, and its size-adjusted version is close to it. Least squares with window-specific names stays at zero, and the TFT passes at 0.25 and fails at zero.}
\caption{Positive control: share of worlds in which B3 passes, by planted effect size.}
\label{fig:pc}
\end{figure}

With recurring names, B3 passes in none of the 1,000 worlds without effects and in 155 and 177 of 200 worlds at $\beta=0.09$ and $0.12$ (Figure~\ref{fig:pc}, $95\%$ Clopper--Pearson intervals). Almost every recurring type is active on at least 50 days, with a median near 300, compared with 20 for the factors planted on R2 presence. The longer activity helps explain the gain over the sign-recovery check on observed presence. Exact presence and constant linear effects favor OLS, so these rates demonstrate feasibility under those conditions.

The rolling-origin test alone over-rejects, passing in $3.5\%$ of worlds without effects at a nominal $1\%$, above the specified $2.5\%$ limit. Its stock-level Wilcoxon test ignores return correlation. B3 remains controlled because the documented-effects test rarely passes without effects ($0.9\%$). Adjusting each test to a $1\%$ false-pass rate preserves the power pattern. Variants with event-varying effects and shifted real returns give similar results, while restricting the control to seven real-calendar types reduces power, especially at small effects (Table~\ref{tab:pc}, Appendix~\ref{app:pc}).

Evidence for the TFT is limited. It passes B3 in all three worlds at $\beta=0.25$, fails in all three without effects, and passes in its single, unreplicated world at $\beta=0.12$. Sign recovery reaches $80\%$ only between $0.1$ and $0.2$ s.d., and estimated magnitudes are $15\%$ to $51\%$ of the planted effects. The realistic-range pass rates therefore describe OLS.

Window-specific names block the temporal test. With the same effects but a new name in every window, B3 passes in none of 200 worlds even at $\beta=0.25$, because no factor meets the activity requirements on both sides of an origin. The documented-effects test alone still passes in 199 worlds, aided by many dated events and names that carry the planted sign. R2's documented rows come from five windows, so its documented-effects failure has a different limitation.

The control also exposes weaknesses in TRACE. Informative labels make B1 undetermined under either null. On the TFT worlds, B2's per-factor checks pass at every $\beta$, including zero, while factual fidelity against the true effects fails at $\beta=0.12$ and $0.25$. B1's rejection rate varies across noise and calendar settings, so the control does not settle which null is appropriate for R2. These diagnostics and the TFT's baseline-factor error are detailed in Appendix~\ref{app:pc}. The combined verdicts for R1, R2 and the control are summarized in Table~\ref{tab:protocol-summary}.

\begin{table}[t]
\centering
\caption{Protocol summary for ECSDE (data-sign variants) and the synthetic positive control.}
\label{tab:protocol-summary}
{\small
\setlength{\tabcolsep}{3pt}
\begin{tabular}{@{}llll@{}}
\toprule
Block & R1 & R2 & Control \\
\midrule
Fidelity guard & PASS & PASS & --- \\
B1 event grounding & FAIL & undetermined & undetermined \\
B2 counterfactual & PASS (ref.) & FAIL & FAIL \\
Sign recovery & $\beta\geq0.3$ & $\beta\geq0.2$ (borderline) & $\beta\geq0.2$ \\
B3 effect validity & FAIL & FAIL & PASS \\
\bottomrule
\end{tabular}
}
\end{table}

\subsection{Limitations}
\label{subsec:limitations}

TRACE has been applied end to end to one generator with the required factor interface. Generators without a factor interface, such as TimeGAN or a Neural SDE, cannot enter all its blocks. The sign-recovery check assumes a linear, constant-effect process, uses one noise draw per stock and covers only factors active on at least 20 days. The positive control's favorable assumptions and limited TFT sample constrain its implications, as discussed in Section~\ref{subsec:pc}.

Price-blind extraction leaves possible outcome information from model memory, reverse causality and non-equity prices (Table~\ref{tab:channels}). All but the last two months of the panel precede GPT-4o-mini's October 2023 knowledge cutoff, and the audit cannot exclude the memory route assessed in Section~\ref{subsec:b1}. Some retained events, including central-bank asset purchases and the Bank of England's 2022 gilt purchases, respond to price falls within the same window. Oil, currency and cryptocurrency moves can also be closely related to returns of energy and bank stocks. R2 uses one prompt and changes several corpus features together, preventing attribution of the improvement to a single choice or generalization to other prompts and models.

The stocks were selected with hindsight in 2026. Activation smoothing and shifts limit temporal resolution (Section~\ref{subsec:b2}). The data-sign estimator learns signs from returns by design, while B1 audits only label construction. The TFT's unmasked attention can also use labels of later days in the same ten-day window (Appendix~\ref{app:defects}).

\section{Conclusion}
\label{sec:conclusion}

ECSDE illustrates how realistic price paths and correct event removals can coexist with unvalidated event effects. Price-informed labels echo returns, while price-blind labels leave effects difficult to identify or test. Limited estimator sensitivity makes effect-test failures inconclusive at plausible magnitudes.

The synthetic control demonstrates that effect validation is feasible with recurring event types, enough active days, known presence and constant linear effects under a correctly specified least-squares estimator.

Future generators should test company-specific news and event-level timestamps, with effects applied on and after the event day instead of throughout a two-week window. A consistently defined, direction-aware taxonomy could support repeated evaluation of the same event type across periods and potentially across stocks. These changes still need evaluation with real labels under varying effects, dependent returns and market-driven event timing. TRACE's grounding rule must also accommodate informative labels, since association alone cannot distinguish them from leakage. Its temporal inference should account for shared calendar dates.

\bibliographystyle{ACM-Reference-Format}
\bibliography{alpha_zotero}

\appendix
\section{Supplementary Material}
\label{sec:appendix}

The supplementary material records data construction, implementation details and additional analyses supporting the main results.

\subsection{Stock Universe}
\label{sec:app-universe}

The 28 stocks are current or former DJIA constituents, grouped by Global Industry Classification Standard (GICS) sector in Table~\ref{tab:universe}, with Consumer merging consumer discretionary and consumer staples. The column $K$ gives the number of distinct factors extracted for each stock in R2, with no factor pruned.

\begin{table}[h]
\centering
\caption{The 28 stocks by sector.}
\label{tab:universe}
\small
\begin{tabular}{@{}llc llc@{}}
\toprule
\textbf{Ticker} & \textbf{Sector} & \textbf{$K$} & \textbf{Ticker} & \textbf{Sector} & \textbf{$K$} \\
\midrule
AAPL & Technology   & 374 & DIS  & Communication     & 354 \\
CRM  & Technology   & 360 & HD   & Consumer     & 373 \\
CSCO & Technology   & 385 & KO   & Consumer     & 353 \\
IBM  & Technology   & 364 & MCD  & Consumer     & 363 \\
MSFT & Technology   & 364 & NKE  & Consumer     & 376 \\
AXP  & Financials   & 403 & PG   & Consumer     & 359 \\
GS   & Financials   & 437 & WMT  & Consumer     & 349 \\
JPM  & Financials   & 403 & AMZN & Consumer     & 354 \\
TRV  & Financials   & 402 & BA   & Industrials  & 374 \\
V    & Financials   & 395 & CAT  & Industrials  & 394 \\
CVX  & Energy       & 396 & HON  & Industrials  & 404 \\
XOM  & Energy       & 422 & MMM  & Industrials  & 397 \\
AMGN & Healthcare   & 361 & JNJ  & Healthcare   & 350 \\
MRK  & Healthcare   & 367 & UNH  & Healthcare   & 358 \\
\bottomrule
\end{tabular}
\end{table}

\subsection{Configuration Differences and Known Issues}
\label{app:defects}

R0 uses the settings in the first column of Table~\ref{tab:defects}. R1 and R2 share the estimation and generation settings in the last column, with label inputs specified in Table~\ref{tab:labelsets}. The extraction alternatives are identified by label set in each row. All configurations run in the same codebase.

\begin{table*}[t]
\centering
\caption{Label inputs and implementation settings for R0 and the comparison configurations.}
\label{tab:defects}
{\small
\begin{tabular}{@{}p{0.33\textwidth}p{0.33\textwidth}p{0.28\textwidth}@{}}
\toprule
R0 settings & Consequence & Alternative settings \\
\midrule
Extraction prompt includes the window's realized prices (A0) & Net direction matched the realized return in $87.5\%$ of windows (independence baseline $50.1\%$) & Price-blind prompt (A1, R2); redacted, pinned contexts (R2) \\
Corpus includes FRED market series and duplicated items; Wikipedia fetched at its retrieval-time revision & $70\%$ of price-blind factor occurrences on this corpus were market readings ($58\%$ with prices in the prompt) & Curated corpus; FRED and SEC stubs excluded; dated revisions (R2) \\
Effect de-normalization adds the mean return to every factor & Effects carried the sample drift & Effects scaled by the return s.d. only (R1, R2) \\
Direction regularization imposes the LLM's sign & Signs were never learned & Sign learned from returns (primary R1, R2) \\
Generator uses response-curve levels and divides daily effects by 63; per-factor noise of about one s.d. & Effects mis-scaled and swamped by noise & Linear drift (\ref{eq:causal_sde}) in daily units, no factor noise (R1, R2) \\
Factor screening uses full-period returns, test years included & Selection leaked test-period information & No return-based screening (R1, R2) \\
\bottomrule
\end{tabular}
}
\end{table*}

\subsubsection{Estimation and temporal alignment}
The TFT's temporal self-attention has no causal mask, so the prediction of day $j$'s return can use labels of following days in the same ten-day window. Its Gaussian likelihood covers five targets, including volume. Model selection on that loss stops early (best epoch at most 7 on 12 of 28 stocks in R1 and 15 of 28 in R2), and planted effects shrink to 18--28\% of their size (R1, seed 0).

Always-on factors such as \texttt{market\_noise} receive arbitrary, seed-dependent effects because zero-ablation evaluates an unseen input state. They are excluded from every test, and calibration cancels most of their drift.

Activations are smoothed over 21 days and shifted by up to $\pm10$ days (Section~\ref{subsec:b2}). Training pairs presence on day $t$ with the return from $t$ to $t{+}1$, while generation applies the effect to the return into $t$, a one-day shift.

\subsubsection{Path generation}
GJR-GARCH(1,1) coefficients are fitted per stock by Gaussian quasi-maximum likelihood, with the intercept set by variance targeting. In simulation, the asymmetry term applies to the squared shock of day $t$ when the shock of day $t{-}1$ is negative, removing the one-day leverage effect. The sign-recovery check and the positive control use a separate GJR-GARCH simulator without this issue.

Innovations are standardized jointly across paths at each date. With 10 paths they are bounded at $\pm3$ and lighter-tailed than a normal (excess kurtosis about $-0.17$), and the per-date mean couples the paths. The skewed Student-$t$ sampler's asymmetry parameter~\cite{fernandez_bayesian_1998} has the wrong sign, giving right-skewed innovations to stocks with negative return skewness.

\subsubsection{Interpretation of checks}
Sparse recurrence, overlapping factor presence and the concentration of documented rows in few calendar windows limit effect validation (Section~\ref{subsec:b3}, Appendix~\ref{app:b3}).

Archived R0 metrics fail the fidelity guard on 20 of 28 stocks for R1 and 15 of 28 for R2. They are not reproduced by the shared codebase under the current numerical-library versions. The reported guard therefore uses R0 paths generated with the same codebase and environment as R1 and R2 (Section~\ref{subsec:gates}).

\subsection{Analysis Choices}
\label{app:analysis-record}

Exploratory work used the same data, including the 2023 rolling origin. B1's verdict rule and calendar-window sensitivity analyses were specified after its result, while the verdict retains the original within-stock null. The $80\%$ sign-recovery rule was applied to the five-seed estimator after its result on R1 presence.

The positive control was designed using the R1/R2 findings, with criteria fixed before simulation. Its real-calendar extension followed the main control results, and its auxiliary-channel revision followed the extension's results (Appendix~\ref{app:pc}). The fidelity guard uses generated R0 paths because archived metrics could not be reproduced (Appendix~\ref{app:defects}).

\subsection{News Contexts}
\label{app:corpus}

The corpus contains $54{,}427$ de-duplicated items from Wikipedia Current Events and SEC filing stubs. Wikipedia day pages are pinned to revisions at or before each window's end (2,191 days), and SEC stubs are excluded at retrieval. For each stock and window, up to 1,000 candidates dated within the window are ranked by embedding similarity to a company query, with lexical company mentions ranked first.

Redaction drops whole items if any sentence mentions stock markets or equities (index names, ``stocks'', ``shares'', market capitalization, listed companies), even without a price move, or contains outcome phrases (``Black Monday'', ``lost most of their value'', net-worth rankings). Link-only topic headers are also dropped. Each context is refilled to exactly 50 items. Reapplying redaction removes nothing.

Two LLM review agents found no surviving equity-outcome report in the final contexts. Their only observed return association was shorter contexts in volatile periods, also present without redaction. Non-equity price moves, including oil, currencies and cryptocurrencies, are retained. Redaction removed about 160 unique items, and about $55\%$ of a 70-item sample were not outcome reports (mergers, IPOs, regulation). The company-mention flag has $100\%$ precision, but only $5.8\%$ of contexts name the company.

A human audit sampled 100 of the 4,340 contexts at random with a fixed seed. It listed all items mentioning a market, index, price or percentage term (459 items) and three random items per context from the remainder (300 items). An author blind to returns marked stock-price moves, other market-price moves and events after the window.

No stock-price move or later event was found. The one-sided $95\%$ Clopper--Pearson upper bounds are $3\%$ for contexts with such a report among the listed items and $1\%$ for reports among the remaining items. Non-equity price moves appeared in 11 items as marked and in 22 when the rule includes every currency, commodity and cryptocurrency move. Mentions of later years described dates announced at the time.

The R2 extraction completed for $28/28$ stocks with $775$--$776$ LLM calls sent per stock ($155$ windows $\times$ $5$, plus retries).

\subsection{B1 Details}
\label{app:b1}

The three label sets cover the same 4,340 stock-windows and 155 calendar windows. Scoring requires a non-zero net label direction and a non-zero return, leaving 3,652 windows for A0, 3,381 for A1 and 4,298 for R2. For A0, agreement is $99.9\%$ on the five stocks labeled from prices alone and $84.1\%$ on the other 23. Market readings account for $58\%$ of A0 factor occurrences. In A1, such readings are drawn from the macro-financial series in the uncurated corpus.

The agreement statistic detects partial contamination in a simulated null. Replacing a null labeler's directions (R2 directions permuted across windows within each stock) with A0 labels in $5\%$ of calendar windows makes the calendar-window interval exclude zero in all 200 draws. At $2.5\%$ contamination, it does so in $70\%$ of draws. Replacing a single stock's R2 labels with its A0 labels is detected for each of the 28 stocks.

Over lags from $-3$ to $+3$ windows, the A0 excess appears only in the same window ($+37.4$ points) and the A1 excess only in the next ($+4.6$, $95\%$ CI $[1.7, 7.3]$). Every R2 interval covers zero.

The echo also appears with other LLMs. In a separate price-informed extraction on 13 stocks, Claude Haiku 4.5 agrees with return signs in $90.8\%$ and Gemini 2.5 Flash in $70.2\%$ of scored windows, against baselines of $50.5\%$ and $50.8\%$. GPT-4o-mini agrees in $86.4\%$ on the same stocks.

Directional agreement beyond chance is measured by Cohen's $\kappa=(A-A^{\mathrm{ind}})/(1-A^{\mathrm{ind}})$. For R2, alignment with the same window's market return, equal-weighted over the other 27 stocks, exceeds its independence baseline by $0.8$ points. The cross-sectional rank correlation with stock-specific returns is $0.02$ ($t=1.25$). In the window beginning March 1, 2020, the net label direction was bullish for 18 of 28 stocks, following the emergency rate cut, while the 28 stocks fell $9\%$ on average.

\subsection{Sign-Recovery Check and Estimator Comparison}
\label{app:power}

The primary TFT uses a five-seed majority sign. It and OLS, the least-squares regression of returns on presence indicators, are evaluated on 238 planted factors with R1 presence and 236 with R2. Sign-recovery intervals use a $95\%$ stock-cluster bootstrap (Table~\ref{tab:power}). Single-seed comparisons use the 238 R1 factors (Table~\ref{tab:estimators}). The alternative TFT rules are exploratory. The primary rule shown there for one seed reaches $0.86$ at $\beta=0.3$ with the five-seed majority.

\begin{table}[h]
\centering
\caption{Sign-recovery check: share of planted signs recovered by the primary TFT and by OLS.}
\label{tab:power}
\resizebox{\linewidth}{!}{%
\setlength{\tabcolsep}{4pt}
\begin{tabular}{@{}lrrrr@{}}
\toprule
$\beta$ (s.d.\ per active day) & 0.05 & 0.1 & 0.2 & 0.3 \\
\midrule
TFT, 5-seed majority (R1) & 0.58 & 0.66 & 0.78 & \textbf{0.86} \\
\quad 95\% CI & [0.52, 0.64] & [0.59, 0.73] & [0.72, 0.83] & [0.82, 0.91] \\
OLS on presence (R1) & 0.59 & 0.69 & 0.83 & 0.91 \\
TFT, 5-seed majority (R2) & 0.61 & 0.66 & \textbf{0.80} & \textbf{0.84} \\
\quad 95\% CI & [0.54, 0.69] & [0.58, 0.74] & [0.74, 0.85] & [0.78, 0.89] \\
OLS on presence (R2) & 0.63 & 0.69 & 0.81 & 0.89 \\
\bottomrule
\end{tabular}%
}
\end{table}

\begin{table}[h]
\centering
\caption{Sign recovery of planted effects by estimator (R1 presence, seed 0).}
\label{tab:estimators}
\small
\setlength{\tabcolsep}{3pt}
\begin{tabular}{@{}lrrrr@{}}
\toprule
$\beta$ & 0.05 & 0.1 & 0.2 & 0.3 \\
\midrule
TFT, primary (NLL selection) & 0.56 & 0.64 & 0.68 & 0.72 \\
TFT, close-MSE selection & 0.55 & 0.60 & 0.75 & 0.78 \\
TFT, close-MSE + causal mask & 0.54 & 0.64 & 0.73 & 0.82 \\
TFT, 60 epochs + causal mask & 0.60 & 0.64 & 0.75 & 0.81 \\
OLS on presence & 0.59 & 0.69 & 0.83 & 0.91 \\
In-window mean minus overall mean & 0.63 & 0.78 & 0.90 & 0.94 \\
\bottomrule
\end{tabular}
\end{table}

Each planted panel uses the stock's real presence matrix, returns from a fitted GJR-GARCH(1,1) model with Student-$t$ errors, and real open/high/low ratios and volume. Ten eligible factors per stock receive random signs, or fewer where fewer qualify. The simulated standard deviation is a median 0.97 (R1) and 0.99 (R2) of the real one. OLS is correctly specified for this design, whose linear effects match the generator's drift.

\begin{figure}[t]
\centering
\includegraphics[width=\columnwidth]{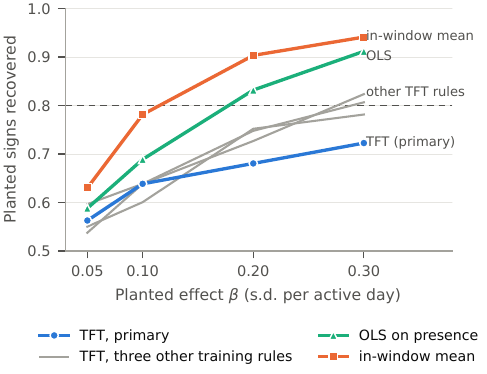}
\Description{Line chart comparing the share of planted signs recovered against the planted effect size for the TFT training rules, least squares on presence and the in-window mean, on R1 presence.}
\caption{Estimator comparison on the R1 planted-effect panels (seed 0).}
\label{fig:estimators}
\end{figure}

The TFT variants differ in model selection, epoch count and causal masking of attention. Selection uses either negative log-likelihood (NLL) over all five targets or mean squared error (MSE) of the close. Their sign-recovery curves are compared with OLS and the in-window mean against the $80\%$ threshold (Figure~\ref{fig:estimators}).

For a factor active in one ten-day window, the ideal Gaussian reference is $\Phi(\beta\sqrt{10})$, giving sign recovery of $0.58$, $0.74$ and $0.83$ at $\beta=0.06$, $0.2$ and $0.3$ (Eq.~\ref{eq:ideal}). Empirical curves can exceed this reference because the planted factors are active on more days. Single-seed TFT results vary with the seed, and estimates shrink to $18$--$28\%$ of the planted size on R1 presence (seed 0).

Assigning a one-day move of $1\%$ uniformly over about ten trading days gives roughly $0.1\%$ per day, less than $0.1$ return standard deviations per active day. This is below the sizes at which any tested estimator recovers at least $80\%$ of planted signs (Section~\ref{subsec:power}). On the event day itself, the same move exceeds half a return standard deviation for the median stock.

\subsection{B2 Details}
\label{app:b2}

\begin{figure}[t]
\centering
\includegraphics[width=\columnwidth]{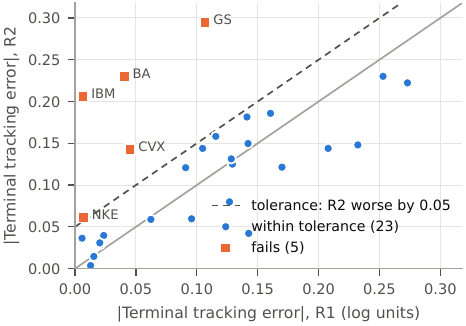}
\Description{Scatter plot of the absolute terminal tracking error per stock, R2 against R1, with the diagonal, the tolerance line and the five stocks that fail the criterion labeled.}
\caption{B2, terminal tracking per stock: absolute terminal tracking error of the factual paths, R2 against R1.}
\label{fig:tracking}
\end{figure}

R2 exceeds R1's absolute terminal-tracking error by more than the 0.05-log-unit tolerance on five stocks. It therefore fails the criterion with 23/28 stocks passing, against 24 required (Figure~\ref{fig:tracking}).

\begin{figure}[t]
\centering
\includegraphics[width=\columnwidth]{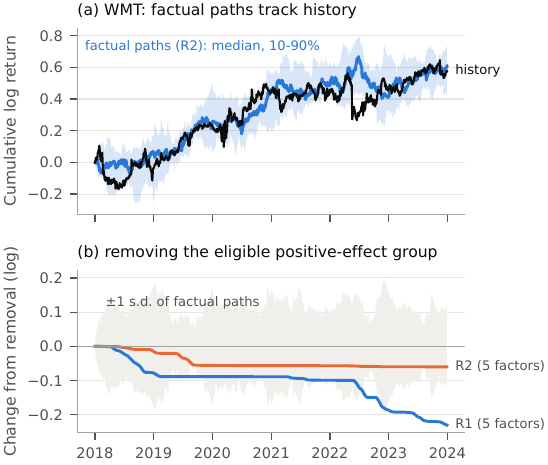}
\Description{Two panels for WMT. The top panel shows the factual simulated paths around the historical cumulative return. The bottom panel shows the change in cumulative return when the positive-effect group is removed, larger for R1 than for R2, against one standard deviation of the factual paths.}
\caption{B2 example (WMT): factual paths against history (a) and matched removal of the eligible positive-effect group (b).}
\label{fig:counterfactual}
\end{figure}

WMT has the median R2 change from removing the positive-effect group ($b_k>0$), among stocks with such a group (Figure~\ref{fig:counterfactual}). Its calibrated factual paths track history (10 paths, seed 1, panel a). Removing the eligible group lowers the six-year cumulative log return by 0.23 in R1 and 0.06 in R2 (panel b). The R2 change stays within $\pm1$ standard deviation of the factual paths (0.12).

For the failing stocks, R2's tracking gap exceeds seed noise, although the pass count depends on the seeds ($20/28$ on seeds 4--10, with BA, CVX, GS, IBM and NKE failing again). The criterion is one-sided. A two-sided version, also failing stocks where R2 tracks better by more than $0.05$, gives $19/28$. Over the whole path, R2 tracks history no worse than R1.

Against the engine without effects ($b=0$, with matched calibration and random numbers), R2 meets the terminal-tracking tolerance on $26/28$ stocks and R1 on $27/28$. R1 improves tracking by more than $0.05$ on 8 stocks and R2 on 5. These sensitivity and engine comparisons are exploratory.

With $b=0$, $-b$ or shuffled $b$, KS changes by at most $0.011$ in R2 (median $0.002$) and $0.010$ in R1, consistent with distributional fit being driven by calibration.

\subsection{B3 Details}
\label{app:b3}

\begin{figure}[t]
\centering
\includegraphics[width=\columnwidth]{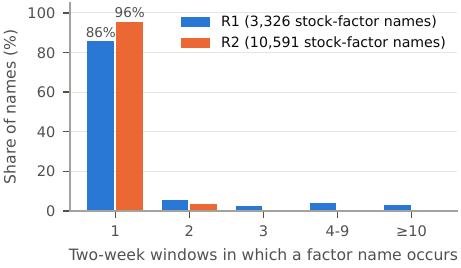}
\Description{Bar chart of the share of stock-factor names by the number of two-week windows in which they occur, for R1 and R2. The majority of names occur in a single window.}
\caption{Share of stock-factor names by the number of two-week windows in which they occur.}
\label{fig:recurrence}
\end{figure}

Most stock-factor names occur in a single two-week window in both R1 and R2 (Figure~\ref{fig:recurrence}).

Recurring event types are split into window-specific names such as \texttt{covid19\_cases\_increase\_tokyo} and \texttt{\_victoria}. Names that recur across stocks copy the extraction prompt's example, \texttt{fed\_rate\_hike\_75bps}. Normalizing case, separators and plurals merges only 30 of 10,591 names and leaves 1 qualifying stock-origin. Topic-based merging would join opposite events, including tariffs imposed and lifted or oil prices rising and falling.

On R2 no stock enters the pooled rolling-origin test, so it is reported as not run.\footnote{The aggregation writes FAIL by default when no stock is eligible for the pooled test.} On R1 the primary five-seed TFT test fails. True-label minus window-permuted agreement is $+0.071$ (one-sided Wilcoxon $p=0.068$, 14 stocks). The median is positive at 1 of 3 origins and exactly $0$ at the other two. Leaving one origin out gives $p=0.41$, $0.10$ and $0.14$. OLS also fails ($+0.056$, $p=0.16$).

The recurring R1 factors are mostly market readings and price-informed descriptions, limiting what these tests can show about learned signs. The label-only predictor, the sign of a factor's mean LLM direction during training, beats the learned signs by $+0.10$ for the TFT and $+0.14$ for OLS. In R1, $87\%$ of factor occurrences align with their window's return, against $48\%$ when price-blind. B1's $87.5\%$ measures the corresponding agreement for each window's net direction. Labels that restate price moves can explain both the rolling-origin near-miss and the label-only advantage. Informative labels can also let the label-only predictor match learned signs (Appendix~\ref{app:pc}).

The documented tightening rows come from the May and June 2022 Federal Reserve windows plus one row. Easing is essentially the March 2020 emergency cut, accounting for 23 of 24 rows. TFT seed signs are weakly stable, with a median row split of 4 to 1 and $43\%$ of tested rows split 3 to 2. The OLS easing agreement is $0.04$.

\subsection{Positive Control}
\label{app:pc}

The synthetic control measures how often B3 passes when event effects are present or absent, while varying recurrence and simulation conditions.

\subsubsection{Worlds}
Each world retains the 28 stocks' 1,509 trading days and 155 two-week windows. Close returns follow a fitted GJR-GARCH(1,1) model with Student-$t$ innovations. A Gaussian copula uses the correlation of the real standardized residuals, yielding a median pairwise return correlation of $0.30$, against $0.46$ in the real panel. Real open, high and low ratios and volume are shifted circularly by 843 trading days to avoid aligning real moves with Federal Open Market Committee (FOMC) announcements or consumer price index (CPI) releases.

Each stock has 12 non-baseline types. These comprise FOMC hikes (15 windows), cuts (5) and holds (29), CPI releases randomly split into hot and cool, own-company earnings beats and misses on a fixed quarterly schedule, and five synthetic types active in a quarter of the windows. A type active on day $t$ shifts the return from $t$ to $t+1$ by $\beta\sigma s$, where $\sigma$ is the stock's real standard deviation. The sign $s$ is negative for hikes, misses and hot releases, positive for cuts, beats and cool releases, and drawn per stock for holds and synthetic types.

Label directions are correct with probability $0.8$ and enter only B1 and the label-only predictor. A leakage gate on B1 statistics for the first 200 worlds without effects finds no sign of outcome information in the main control's labels. Label and noise draws are shared across $\beta$, so the intervals are marginal.

\subsubsection{Settings and results}
OLS is scored on 200 worlds per cell (Table~\ref{tab:pc}), with 1,000 worlds without effects for calibration. B3's false-pass rate must be at most $2.5\%$ (observed 0 of 1,000). The same limit applies to each component test. Rolling origin fails this criterion with 35 of 1,000 passes, while documented effects passes with 9 of 1,000. The code check requires at least 160 of 200 passes at $\beta=0.25$ (observed 200).

Size-adjusted thresholds use the same worlds without effects, so their $1\%$ rate holds by construction. Applied to shifted real returns without effects, the adjusted rolling-origin test still passes in 5 of 200 worlds.

\begin{table}[h]
\centering
\caption{Positive-control settings: worlds in which B3 passes, of 200 unless shown (OLS except the last row).}
\label{tab:pc}
\small
\setlength{\tabcolsep}{3pt}
\begin{tabular}{@{}lrrrrrr@{}}
\toprule
Setting, $\beta$ & 0 & 0.06 & 0.09 & 0.12 & 0.18 & 0.25 \\
\midrule
Recurring names & 0/1000 & 89 & 155 & 177 & 198 & 200 \\
Window-specific names & 0 & --- & --- & 0 & --- & 0 \\
Independent noise & 0 & --- & --- & --- & --- & 200 \\
Effects vary by event & --- & --- & --- & 163 & --- & 180 \\
Shifted real returns & 0 & --- & --- & 180 & --- & --- \\
Real-calendar types only & 0/1000 & 39 & 129 & 168 & 198 & 199 \\
TFT, recurring names & 0/3 & --- & --- & 1/1 & --- & 3/3 \\
\bottomrule
\end{tabular}
\end{table}

\subsubsection{Calibration and robustness}
The unadjusted rolling-origin test passes in 2 of 200 worlds without effects under independent noise and in 10 of 200 under circularly shifted real returns. With each test calibrated to a $1\%$ false-pass rate, B3 passes in 70, 153 and 177 of 200 worlds at $\beta=0.06$, $0.09$ and $0.12$. Event-varying effects yield 163 of 200 passes at $\beta=0.12$. Shifted real returns yield no passes without effects and 180 of 200 at $\beta=0.12$, although every replicate reuses one real path.

For $\beta>0$, B1 is undetermined in every world under either null. Without effects, B1's within-stock null rejects in $8.0\%$ of worlds at a nominal $5\%$, in $8.5\%$ with independent noise, in $5.0\%$ with shifted real returns and in $13.7\%$ with only real-calendar types. The calendar-window interval excludes zero from above in $2.5\%$, its nominal rate.

\subsubsection{Real-calendar setting}
To test whether the control's results depend on synthetic event types, the real-calendar setting retains only the seven types with real counterparts. The open, high and low ratios and volume are shifted by a random offset per world.

With the fixed 843-day shift used in the main control, this setting fails the leakage gate. Over the first 200 worlds without effects, the placebo excess is $-0.28$ points, with a 99.5\% interval from $-0.55$ to $-0.004$ points that excludes zero on the negative side, opposite to leakage. The gate allows chance rejection at a rate of at most $1\%$. The B1 statistics are centered on 1,000 fresh worlds. Holding the open price fixed across worlds is a possible source of B1 bias, but was not established as the cause of the gate failure.

Random shifts pass the gate. B3 gives identical results with fixed and random shifts in all 2,000 worlds because it uses only close-to-close returns and presence. Without effects, B1's within-stock rejection rate is $13.7\%$ with random shifts and $12.8\%$ with the fixed shift. B3 passes in none of 1,000 worlds, rolling origin in 24 and documented effects in 8.

With only real-calendar types, B3 passes in 39, 129 and 168 of 200 worlds at $\beta=0.06$, $0.09$ and $0.12$. The roughly $20\%$ pass rate at $0.06$ mainly reflects fewer eligible factors. Their median number per stock and origin is 6 (5 at the 2021 origin), against 10--11 in the main control.

\subsubsection{Estimator behavior and test limitations}
The pass-rate curve describes OLS, correctly specified for the planted design. The TFT recovers $67\%$, $77\%$, $91\%$ and $98\%$ of planted signs at $0.05$, $0.1$, $0.2$ and $0.3$ s.d. Its median estimated effect is $27\%$ to $51\%$ of the planted size at $\beta=0.25$ and $15\%$ at $0.12$.

At $\beta=0.09$ and $0.12$, most documented-effects failures (25 of 43 and 20 of 23, against 31 of 87 at $0.06$) arise from the requirement that no class with at least 20 rows agree below $0.50$. These failures mostly involve the Fed-cut class, a single cluster. With window-specific names, rolling origin cannot run, while documented effects passes in 199 and 164 of 200 worlds at $\beta=0.25$ and $0.12$.

The rolling-origin comparison of true-label and label-only agreement passes in none of 200 worlds at any $\beta$ because the label directions are informative. The next-window placebo also retains signal from informative labels. Its excess is about an eighth of the same-window excess, and its interval excludes zero in $55\%$ of worlds at $\beta=0.25$.

On the TFT worlds, factual fidelity against a reference with true effects holds on 8, 14 and 13 of 28 stocks at $\beta=0.25$ and 19 at $0.12$, against 24 required. The engine without effects also fails (12, 16 and 14 of 28 at $\beta=0.25$ and 21 at $0.12$). The TFT assigns a spurious $+0.11$ s.d.\ effect to the always-on baseline factor, whose true effect is zero. Offsetting it likely worsens tracking relative to the engine without effects. In these four worlds, drift corrections are 2.6 to 8.3 times those of the true-effect reference, against 2.2 to 3.3 times for the engine without effects.

\subsection{Secondary Variants}
\label{app:extra}

The secondary analyses examine whether sign constraints from the LLM or a simpler least-squares estimator change the protocol outcomes.

\subsubsection{LLM-sign variants}
The secondary LLM-sign variants pull TFT signs toward the label directions (Section~\ref{sec:pipeline_overview}). R2 reuses the data-sign labels byte for byte, giving the same B1 result. Both variants meet B2's per-factor criteria on 28/28 stocks. The optional group criteria hold on 13/28 for R2, against 27/28 for R2's data-sign variant. Factual fidelity relative to R1's data-sign variant passes on 25/28 for R1 and 24/28 for R2. Both therefore pass B2.

B3 was not run. The shared labels leave R2 with no eligible stock for rolling origin and only five calendar windows for documented effects. R1 retains price-informed labels.

\subsubsection{OLS secondary}
OLS fails rolling origin on R1 ($+0.056$, $p=0.16$, 14 stocks) and cannot run it on R2 because no stock qualifies. It also fails documented effects on R2 ($0.44$, $p=0.59$). The R2 results are discussed in Section~\ref{subsec:b3} and the R1 result in Appendix~\ref{app:b3}.

\subsection{Engine Details}
\label{app:engine}

The GJR-GARCH(1,1) in Eq.~\ref{eq:causal_sde} is fitted per stock without regime dependence. Its skewed Student-$t$ innovations are standardized jointly across paths at each date (Appendix~\ref{app:defects}). With 10 paths they are bounded at $\pm3$, so heavy tails come from variance dynamics and jumps.

A change-point rule splits the real series into two segments. Jump intensity rises at least threefold in a segment whose mean return is below $-0.02\%$ per day or whose volatility exceeds 1.3 times the overall level. This occurs on 5 of 28 stocks, at $\times3.0$--$3.2$.

Within each segment, drift corrections close $54$--$60\%$ of the gap between synthetic and real mean returns, or the full gap if a path would retain a positive mean in a negative-mean segment. Every 63 days, half the remaining cumulative gap is added back with a 21-day half-life.

\subsection{Open, High, Low and Volume Auxiliary Models}
\label{sec:app-ohlcv}

The generator evolves the close price $C_t$ only. Open prices apply a log-normal overnight gap to the previous close, $O_t = C_{t-1}\exp(\varepsilon_t^{\text{gap}})$, with $\varepsilon_t^{\text{gap}}\sim\mathcal{N}(0,\sigma_{\text{gap}}^2)$ estimated from $\ln(O_t/C_{t-1})$. High and low prices, $H_t$ and $L_t$, are excursions from the open--close range, generated as follows:
\begin{equation*}
    H_t=\max(O_t,C_t)\,e^{|\varepsilon_t^{h}|},\qquad L_t=\min(O_t,C_t)\,e^{-|\varepsilon_t^{l}|},
\end{equation*}
where $\varepsilon_t^{h}\sim\mathcal{N}(0,\sigma_h^2)$ and $\varepsilon_t^{l}\sim\mathcal{N}(0,\sigma_l^2)$, with $\sigma_h$ and $\sigma_l$ the standard deviations of the real log-excursions of the high above and the low below the open--close range. The ordering $L_t\leq\min(O_t,C_t)\leq\max(O_t,C_t)\leq H_t$ is enforced. Volume $V_t$ follows a log-normal first-order autoregressive process with return coupling~\cite{cont_empirical_2001} and day-of-week effects:
\begin{equation}
    \ln V_t = \gamma \ln V_{t-1} + (1-\gamma)\,\alpha + \eta\,|\hat r_t| + \delta_{j(t)} + \varepsilon_t^{v},
    \label{eq:volume}
\end{equation}
where $\gamma$ is the lag-one autocorrelation of real log volume, $\alpha$ the mean of real log volume, $\eta$ a positive coefficient coupling volume to the absolute synthetic return $|\hat r_t|$, $\delta_{j(t)}$ the mean of real log volume on the weekday $j(t)$ of day $t$ minus $\alpha$ and $\varepsilon_t^{v}$ a Gaussian residual with the standard deviation of the autoregressive residuals of real log volume. Simulated volume is then clipped and rescaled to the real mean volume.

The volume coefficient $\eta$ is estimated against the first simulated day's returns across paths. It falls back to $5$ in runs with at most 10 paths and pairs unrelated returns otherwise. Synthetic volume enters no check.

\subsection{Broader Impacts}
\label{sec:app-broader-impacts}

Generators with explicit event attribution could support stress testing and scenario analysis where market data are scarce. TRACE provides checks for evaluating their event claims. Applications of synthetic and counterfactual paths still require validation on real data.

\subsection{Declaration of LLM Usage}
\label{sec:app-llm-usage}

In P1, GPT-4o-mini (OpenAI, through OpenRouter) extracts named factors, directions and magnitudes from Wikipedia Current Events contexts (Section~\ref{sec:methodology}). These labels are part of the method under study. GPT-4o-mini also answers the recall probe, and Claude Haiku 4.5 and Gemini 2.5 Flash supply cross-model labels. Other study inputs include human marks for the news-context and documented-effects audits, and qualitative context inspections by LLM review agents (Section~\ref{sec:protocol} and Appendix~\ref{app:corpus}). All reported statistics are computed by code from saved inputs and outputs. Synthetic price and volume paths are deterministic given the fitted model and recorded seeds, without LLM generation, editing or selection of those paths.

LLMs assisted with analysis scripts, and manuscript drafting and revision from author-approved results. LLM review agents checked claims and recomputed the main numbers from saved outputs. Related-work candidates retrieved with LLM assistance were checked against their published records. No LLM was used to prove mathematical claims.

The authors reviewed all AI-assisted work and resulting corrections and take responsibility for the content.

\subsection{Reproducibility, Compute and Licenses}
\label{sec:app-reproducibility}

\sloppy
The code, results and a data bundle are available at \mbox{\url{https://github.com/alpha-synthesis/trace-arxiv}}, and the data bundle is also archived at \mbox{\url{https://doi.org/10.5281/zenodo.23600332}}. The repository includes a script that downloads the market prices, which are not redistributed. The experiments use the settings below.
\begin{itemize}
  \item \textbf{Extraction:} GPT-4o-mini via OpenRouter, temperature $0.05$, five samples per window, 155 two-week windows per stock, 50 context items of at most 500 characters.
  \item \textbf{Effect estimation:} TFT with 10 lags, 300 epochs (200 in the rolling-origin refits), batch 64, learning rate $10^{-3}$, early-stopping patience 30, validation on the last 15\% of windows, seeds 0--4 for sign tests.
  \item \textbf{Generation:} 10 paths per stock at seed 42. B2 uses seeds 1--5 per factor, 1--10 per group and 1--3 for the factual-fidelity criterion, and the fidelity guard uses 30 paths at seed 7.
\end{itemize}
The ECSDE experiments ran on an Intel Core 7 240H (32\,GB) with an NVIDIA RTX 5050 Laptop GPU (8\,GB). The R2 data-sign run took 2\,h 28\,min, including 62\,min for extraction. The positive control (Section~\ref{subsec:pc}) ran on a shared server with 32 CPU worker processes and one NVIDIA A100 GPU (80\,GB).

The code is under the MIT License, Wikipedia content under CC BY-SA 4.0 and the labels and results under CC BY 4.0. Market data (Yahoo Finance via \texttt{yfinance}) and LLM access are subject to their providers' terms.

\end{document}